\documentclass[11pt]{article}
\usepackage{amsmath,amssymb,mathtools}
\usepackage[margin=2.5cm]{geometry}
\usepackage{xcolor}
\usepackage{graphicx}
\usepackage{cite}
\usepackage[colorlinks=true,linkcolor=blue!50!black,citecolor=blue!50!black]{hyperref}
\numberwithin{equation}{section}

\DeclareMathOperator{\Tr}{Tr}
\DeclareMathOperator{\capp}{cap}
\graphicspath{{./}{Volcanica LaTeX Template/}}

\title{Conformal covariance of the Dyson integral on a closed curve}
\author{Aidan Etterer$^{1}$ and Paul Wiegmann$^{2}$\\[8pt]
\small $^1$\,The College, University of Chicago, Chicago, IL 60637, USA\\[4pt]
\small $^2$\,Leinweber Institute for Theoretical Physics,\\
\small Kadanoff Center for Theoretical Physics and Enrico Fermi Institute,\\
\small University of Chicago, Chicago, IL 60637, USA}
\date{December 2026}

\begin{document}
\maketitle
\begin{abstract}
We study a geometric deformation of the Dyson integral, the partition function of $N$ particles with pairwise Coulomb interactions, in which the circle is replaced by a smooth closed curve in the plane.
We show that, with a particular choice of the measure which we call {\it neutral}, the limit of a large number of particles reveals a conformal symmetry that is absent at any finite $N$.
That is, the change of the integral under a deformation of the curve is generated by the Virasoro algebra with central charge $c=1$.
In this limit the relative partition function, the ratio of the integral to Dyson's integral on the circle, is the square root of the relative determinant of the Neumann-jump operator of the curve. This determinant is a functional of the curve's conformal welding, i.e. of the mismatch of the conformal maps of its interior and exterior onto the interior and exterior of the unit disk.
We compute the two leading terms of the large-$N$ expansion by representing the deformed Dyson integral as a Gaussian field theory on the curve, with a string of vertex operators representing the particles. We find that the first subleading correction amounts to a small dilatation of the curve, generated by the zero mode of the Virasoro algebra.
\end{abstract}

\section{Introduction and Background}
\label{introduction}
In 1962, Freeman Dyson \cite{Dyson1962} computed the following integral:
\begin{align}
    Z_N(\mathbb{S}^1)=\frac 1{(2 \pi)^N }\int_0^{2 \pi} \dots \int_0^{2 \pi} \prod_{k=1}^N d \vartheta_k \prod_{i<j}^N |e^{i \vartheta_i} - e^{i \vartheta_j}|^{2 \beta} = \, \frac{\Gamma(1+N\beta)}{\Gamma(1+\beta)^N}.
    \label{eq: Dyson}
\end{align}
This integral can be interpreted as the partition function of $N$ particles that are constrained to remain on the unit circle and interact through the pairwise potential $-\log|z_i-z_j|$.
This system, the Dyson gas, is sometimes called the $\beta$-ensemble, and other times the Coulomb gas.\footnote{We use the normalization of $\beta$ of Ref.~\cite{WiegmannZabrodin2022}, in which $\beta=1$ is the point of free fermions; Dyson's index, the $\beta$ of random-matrix theory, is $2\beta$.}

The exact result for the Dyson integral leads to a natural question about how our partition function $Z_N$ depends on the geometry of its support more generally.

We consider a smooth geometric deformation of the circular support of the Dyson integral into an arbitrary closed plane curve $\Gamma$, with interior region $B$, and we deform the measure accordingly.
There is a two-parameter family of measures on the deformed support which are consistent with the measure on the circle.
Like the pair factor, $|z_i-z_j|^{2\beta}=(z_i-z_j)^\beta(\bar z_i-\bar z_j)^\beta$, the measure of each particle factorizes into a holomorphic and an antiholomorphic part.
It is labelled by two real parameters $j$ and $\bar j$, and under rotations and dilations of the curve it transforms as a field of conformal weights $(j,\bar j)$.
We  write our family of deformed integrals as
\begin{align}
    Z_N^{j \bar{j}}(\Gamma) =\frac 1{(2 \pi)^N } \oint_{\Gamma} \dots \oint_{\Gamma} \prod_{k=1}^N d \mu^{j \bar{j}}(z_k, \bar{z}_k) \prod_{i<j}^N |z_i-z_j|^{2 \beta}.
    \label{eq: general integral}
\end{align}
Explicitly
\begin{align}
    d \mu^{j \bar{j}}(z_k, \bar{z}_k) = \left(i\frac{d\vartheta_k}{d z_k}\right)^{-j} \left(-i\frac{d\vartheta_k}{d \bar{z}_k}\right)^{-\bar{j}}  d\vartheta(z_k),
\end{align}
where, up to a factor of $2\pi$, this $d\vartheta(z)$ is the harmonic measure of the curve $\Gamma$ as seen from infinity.
For our measure to be single-valued, we require $j = \bar{j}$.
This leaves one parameter free to choose.
We now motivate a choice of the parameter $j$.
We first note the following relationship between the integrands of \eqref{eq: Dyson} and \eqref{eq: general integral}:
\begin{align}
    \prod_{l=1}^Nd\vartheta(z_l) \prod_{k=1}^N\left|\frac{d\vartheta_k}{d z_k} \right|^{-\beta} \prod_{i<j}^N |z_i-z_j|^{2 \beta} = \prod_{l=1}^N d\vartheta(z_l)\prod_{i<j}^N |e^{i \vartheta_i} - e^{i \vartheta_j}|^{2 \beta} \prod_{k, m = 1}^N \left|\frac{z_k - z_m}{e^{i \vartheta_k} - e^{i \vartheta_m}} \right|^\beta,
\end{align}
where in the last product on the right-hand side the diagonal terms, $k = m$, are the self-energies of the particles, understood as the limit $\left|\frac{dz_k}{d \vartheta_k} \right|$.
We want the integrand of \eqref{eq: general integral} to be equal to the left-hand side above, so that the measure supplies the self-energy terms and no one-body factor is left.
This condition fixes the remaining parameter, $j = \beta/2$, and defines what we call the ``neutral'' measure, or the neutral ensemble of the Dyson gas.
We will see that this particular measure yields the conformal covariance we are after.
With this measure, the integral, written with the arc-length element and with the angle $\vartheta$, is
\begin{align}
     Z_N(\Gamma) = &\frac 1{(2 \pi)^N }\oint_\Gamma \dots \oint_\Gamma \prod_{k=1}^N |dz_k| \, \left| \frac{d\vartheta_k}{d z_k}\right|^{1-\beta} \prod_{i<j}^N |z_i - z_j|^{2 \beta} =
     \nonumber \\
     &\int_{0}^{2 \pi} \dots \int_{0}^{2 \pi} \prod_{k=1}^N \frac{d\vartheta_k}{2\pi} \, |w'(z(\vartheta_k))|^{-\beta} \prod_{i<j}^N |z(\vartheta_i) - z(\vartheta_j)|^{2 \beta}.
    \label{eq: better_formulation}
\end{align}

We recall that the harmonic measure of an arc of $\Gamma$ seen from infinity is the probability that a Brownian path coming from infinity first hits $\Gamma$ on that arc. At large $N$ the density of the particles is the harmonic measure (Sec.~\ref{sec: equilibrium}).
Explicitly, $d\vartheta=\partial_n G_\infty\,|dz|$, where $\partial_n$ is the outward normal derivative and $G_\infty$ is the Green function of the exterior of $\Gamma$ with its pole at infinity: $G_\infty$ is harmonic outside $\Gamma$, vanishes on $\Gamma$, and $G_\infty=\log|z|-\log\capp(\Gamma)+o(1)$ as $z\to\infty$, which also defines the capacity.
The harmonic measure is expressed through the conformal map $w: \mathbb{C} \setminus B \to \mathbb{C} \setminus \mathbb{D}$ of the exterior of the curve onto the exterior of the unit disk.
The map is normalized at infinity, the point from which the harmonic measure is seen: $w(z) = z/\capp(\Gamma) + O(1)$ as $z \to \infty$.
The map is related to the Green function by $G_\infty=\log|w|$, and to our harmonic measure angle through $\vartheta =\arg w(z)$; consequently $d\vartheta=|w'|\,|dz|$ and $|w'(z)| = \left| \frac{d\vartheta}{d z}\right|$ on $\Gamma$.
We use both $w$ and $\vartheta$ throughout this paper.
One may additionally define an interior conformal map $w_{\text{int}}(z)$ from the interior of the curve to the interior of the disk.
However, we do not make use of this until Section \ref{sec: spin}.
On the circle, these factors of $|w'|$ in the measure are just $1$, reproducing the original Dyson integral from \eqref{eq: Dyson}.
A dilation of our curve, changing its capacity by a factor $\lambda$, transforms our partition function $Z_N(\Gamma)$ by the following rule:
\begin{align}
    Z_N(\lambda \Gamma) = \lambda^{\beta N^2} Z_N(\Gamma).
\end{align}
 To simplify the formulas, we will only consider curves with $\capp(\Gamma) = 1$. 

At large $N$, we can compare the free energy of $Z_N(\Gamma)$ to that of Dyson's $Z_N(\mathbb{S}^1)$ in an expansion:
\begin{align}
    \log \frac{Z_N(\Gamma)}{Z_N(\mathbb{S}^1)} = F(\Gamma) + \sum_{k=1}^{\infty} \frac{a_k(\Gamma)}{N^k}.
    \label{eq: log_expansion}
\end{align}
We note that at $\beta=1$ our $Z_N(\Gamma)$ in \eqref{eq: better_formulation} is a Gram determinant of the polynomials orthogonal on $\Gamma$ with respect to the arc length measure $|dz|$.
By the asymptotics of these polynomials \cite{Widom1969}, $\log[Z_N(\Gamma)/Z_N(\mathbb S^1)]$ converges to $F$ faster than any power of $1/N$.
Hence, at $\beta=1$, $a_k=0$ for all $k\geq 1$.
It is in this expansion that an interesting connection emerges: the $O(1)$ dependence of $\log \,[Z_N(\Gamma)/Z_N(\mathbb{S}^1)]$ on the shape of the curve is the same as that of objects which emerge in 2D conformal field theory.
Smooth deformations of the support at finite $N$ create unwieldy changes in $\log Z_N(\Gamma)$, while as $N \to \infty$ smooth deformations transform $\log Z_N(\Gamma)$ covariantly.
Our measure is invariant under rotations of the curve about any point: the particles carry no spin.
If this requirement is lifted, we find a class of measures with spin that also yield conformal covariance.
This class of measures is considered in a forthcoming paper~\cite{AW}.

The Dyson integral on a curve has attracted some attention recently \cite{WiegmannZabrodin2022,CourteautJohansson2025}.
These papers focused on the arc-length measure, $j=1/2$.
That measure produces a conformal part of $F$, but also a non-conformal addition that spoils the symmetry.
The conformal part of $F$ is one half of the logarithm of the relative determinant of the Neumann-jump operator of the curve.
It is a functional of the conformal welding of the curve, i.e.\ of the mismatch of the conformal maps of its interior and exterior onto the interior and exterior of the unit disk.
This object is related to several mathematical objects that appeared in various contexts and remain of current interest in the mathematical literature: the conformal welding of a Jordan curve and its Schwarzian derivative, the variational formulas for the Neumann-jump operator and its determinant, and the coadjoint action of the Virasoro algebra \cite{Witten1988,TakhtajanTeo2006,Wang2019SLE,Wang2019,ViklundWang2020,SungWang2024}.
Our focus, however, is on how these objects emerge from the large-$N$ limit of the deformed Dyson integral; to keep the text self-contained, we present independent derivations of the results we need.

Past papers have studied the behavior of the partition function in the large-$N$ limit using several methods, notably the loop equation \cite{WiegmannZabrodin2022}.
Courteaut and Johansson \cite{CourteautJohansson2025} obtained the same large-$N$ asymptotics through the Grunsky operator.
Related results have also been obtained for the analogous deformation of the Selberg integral, that is, the integral with the same pair factor over an arbitrary open arc \cite{CourteautJohanssonViklund2025}.

Here we will develop a field theory approach to this problem, adapting a method devised by Ferrari and Klevtsov \cite{FerrariKlevtsov2014} in their study of the Coulomb gas on curved surfaces.
The method yields the large-$N$ expansion of $\log \,[Z_N(\Gamma)/Z_N(\mathbb{S}^1)]$ in an economical way.

In Section \ref{sec: Field representation} we represent $Z_N(\Gamma)$ as a path integral over a field on the curve.
In Section \ref{sec: computation} we compute $F(\Gamma)$ and $a_1(\Gamma)$ by a saddle-point expansion of this path integral.
In Section \ref{sec: displacement} we show that the correction $a_1(\Gamma)$ amounts to a displacement of the curve across the level lines of the exterior map, and in Section \ref{sec: spin} we discuss the conformal covariance of $F(\Gamma)$, which $a_1(\Gamma)$ inherits.
\section{Equilibrium measure and field representation}
\label{sec: Field representation}
The field representation rests on one property of the gas at large $N$.
To leading order the particles are equally spaced in the angle $\vartheta$.
We recall this property in Sec.~\ref{sec: equilibrium}, and the same property gives the Neumann-jump operator in Sec.~\ref{sec: Neumann jump}.
The field representation itself is constructed in Sec.~\ref{sec: vertex}.

\subsection{Equilibrium measure}
\label{sec: equilibrium}
In electrostatic language, the pair factor is the Boltzmann weight of $N$ unit charges on $\Gamma$ that interact through the two-dimensional Coulomb potential
\begin{align}\label{G}
G(z,z')=-\frac{1}{2\pi}\log|z-z'| .
\end{align}
Written through the density of the particles on the curve, $\rho(z)=\frac1N\sum_k\delta(z-z_k)$, normalized by $\oint_\Gamma\rho\,|dz|=1$, it reads
\begin{align}\label{eq: energy}
\prod_{i<j}^N|z_i-z_j|^{2\beta}\simeq\exp\Big(-2\pi\beta N^2\oint_\Gamma\oint_\Gamma G(z,z')\,\rho(z)\,\rho(z')\,|dz|\,|dz'|\Big),
\end{align}
up to terms of lower order in $N$ in the exponent; the self-interaction $z=z'$, excluded on the left-hand side, enters only these terms.
The exponent is of order $N^2$, while the measure and the entropy of the particles contribute terms of order $N$.
At large $N$ the density therefore minimizes the electrostatic energy in \eqref{eq: energy} at a fixed total charge.
The minimizing density is called the equilibrium measure, $\rho_{\rm eq}$.
This is the problem of a conductor: a unit charge placed on a conductor of the shape $\Gamma$ spreads so that its potential
$\Phi_{\rm eq}(z)=\oint_\Gamma G(z,z')\,\rho_{\rm eq}(z')\,|dz'|$
is constant along $\Gamma$, and no particle is pushed along the curve.
The potential is then constant inside $\Gamma$ as well.
Outside $\Gamma$ it is harmonic, constant on $\Gamma$, and behaves as $-\frac1{2\pi}\log|z|$ at infinity, so that $\Phi_{\rm eq}=-\frac1{2\pi}G_\infty$, where $G_\infty$ is the Green function that defines the harmonic measure (Sec.~\ref{introduction}; recall $\capp(\Gamma)=1$).
The charge density is the jump of the normal derivative of the potential across $\Gamma$, $\rho_{\rm eq}=\partial_n\Phi_{\rm eq}\big|_{\rm in}-\partial_n\Phi_{\rm eq}\big|_{\rm out}=\frac1{2\pi}\partial_nG_\infty$.
Hence 
the equilibrium density of the particles is the harmonic measure seen from infinity \cite{WiegmannZabrodin2022},
\begin{equation}\label{rho}
\rho_{\rm eq}\,|dz|=d\vartheta/2\pi.
\end{equation}
The particles are equally spaced in $\vartheta$, and their images $e^{i\vartheta_k}$ on the unit circle are equally spaced, with the spacing $2\pi/N$, as in Dyson's integral.
Since the potential vanishes on $\Gamma$,
\begin{align}\label{eq: potential}
\oint_\Gamma G(z,z')\,d\vartheta'=0,\qquad z\in\Gamma :
\end{align}
a charge uniform in $\vartheta$ creates no potential on the curve.

\subsection{The Neumann-jump operator}
\label{sec: Neumann jump}
The same electrostatics describes the fluctuations of the density about $\rho_{\rm eq}$, as long as the density can be treated as continuous, and it defines the operator of the field theory.
A charge $\rho\,|dz|$ on $\Gamma$ with zero total charge creates the potential
\begin{align}\label{eq: single layer}
\Phi(z)=\oint_\Gamma G(z,z')\,\rho(z')\,|dz'| ,
\end{align}
the single-layer potential.
It is harmonic inside and outside $\Gamma$, continuous across $\Gamma$, and its normal derivative jumps by the charge.
We write $\phi$ for its value on $\Gamma$, and $\Phi_{\text{in}}$, $\Phi_{\text{out}}$ for its restrictions to $B$ and to $\mathbb{C}\setminus B$, the harmonic extensions of $\phi$ to the two sides of the curve.
Then
\begin{align}
    {\mathcal{N}}\phi\, d\vartheta = \big[ \partial_n \Phi_{\text{in}} - \partial_n\Phi_{\text{out}} \big] |dz| = \rho\,|dz| .
    \label{eq: Neumann}
\end{align}
Here $\partial_n$ is the derivative along the outward normal to $\Gamma$, and each extension is differentiated on its own side of the curve.
The operator $\mathcal N$, which takes the potential on the curve to the charge per unit $\vartheta$ that creates it, is the Neumann-jump operator, and the single-layer operator with the kernel $G$ is its inverse.
Note that we defined $\mathcal N$ relative to the harmonic measure $d\vartheta$ and not the arc length $|dz|$; on the unit circle it is $\mathcal{N}_\circ=2|\partial_{\vartheta}|$, which multiplies $e^{ik\vartheta}$ by $2|k|$.
By \eqref{eq: potential}, a charge uniform in $\vartheta$ creates no potential on $\Gamma$, and a constant potential needs no charge: constants are the zero mode of both operators.
We therefore work in the class of functions with zero mean over $d\vartheta$.
In this class $\Phi_{\text{out}}(z,\bar z)=O(1/|z|)$.

\subsection{Vertex operators}
\label{sec: vertex}
Our path integral will be over real fields $\phi$ on $\Gamma$ in this class, with zero mean over $d\vartheta$.
The form of the integrand in \eqref{eq: better_formulation} fixes our path integral representation.
We represent the integrand in \eqref{eq: better_formulation} as the Gaussian average of a string of vertex operators, one for each particle, with a suitable action $S[\phi]$:
\begin{align}
    \prod_{k=1}^N |w'(z(\vartheta_k))|^{-\beta}\prod_{i<j}^N |z(\vartheta_i) - z(\vartheta_j)|^{2 \beta} =  \frac{1}{Z_G(\Gamma)} \int \mathcal{D} \phi \, e^{-S[\phi]} \prod_{k=1}^N e^{i \phi(\vartheta_k)},
    \label{eq: first path integral}
\end{align}
with  the normalization factor
\begin{align}
    Z_G(\Gamma) = \int \mathcal{D} \phi \, e^{-S[\phi]}.
\end{align}
Comparing the two sides of \eqref{eq: first path integral}, we see that the vertex operator $e^{i\phi}$ has dimension $\beta$.
Its normalization requires a short-distance cutoff, which we fix in the angle $\vartheta$, at the mean spacing $2\pi/N$ of the particles in the equilibrium measure \eqref{rho}.
In the $z$-plane this cutoff is $2\pi/(N|w'|)$, different at different points of the curve.

The logarithmic interaction of the particles motivates an action with the Neumann-jump operator of Sec.~\ref{sec: Neumann jump} as its kinetic term,
\begin{align}
    S[\phi] = \frac{1}{8 \pi \beta} \int_0^{2 \pi} d\vartheta \, \phi {\mathcal{N}}\phi.
    \label{eq: action}
\end{align}
The coefficient $1/8\pi\beta$ gives the two-point function 
\begin{align}\label{GGG}
\langle\phi(z)\phi(z')\rangle=4\pi\beta\,G=-2\beta\log|z-z'|,\qquad z,\, z'\in\Gamma .
\end{align}
The two-point function \eqref{GGG} is not defined at coinciding points.
We write $\log|z-z'|=\log|e^{i\vartheta}-e^{i\vartheta'}|+\log|(z-z')/(e^{i\vartheta}-e^{i\vartheta'})|$.
With the cutoff fixed in $\vartheta$, the first term is regularized in the same way at every point and on every curve, and the second tends to $\log|dz/d\vartheta|$.
Hence, up to a constant absorbed into the normalization of the vertex, the Green function at coinciding points is
\begin{align}\label{reg}
   {G}_{\text{reg.}}(z)=  \frac{1}{2 \pi} \log{\left |\frac{d\vartheta}{dz }\right |}=\frac{1}{2 \pi} \log{|w'(z)|} , \qquad z\in\Gamma.
\end{align}
With these data we compute the RHS of \eqref{eq: first path integral} by taking the Gaussian integral
\begin{align}\label{GG}
     \exp{\left(- 2 \pi \beta\left[ \sum_{i\neq j = 1}^N {G}(z(\vartheta_i), z(\vartheta_j)) +\sum_{i = 1}^N {G}_{\text{reg.}}(z(\vartheta_i))\right]\right)}.
\end{align}
With \eqref{G} and \eqref{reg} we obtain the LHS of \eqref{eq: first path integral}.
The first sum in \eqref{GG} reproduces the pair interaction, the second the self-contraction factor $|w'|^{-\beta}$, which reflects the dimension $\beta$ of the vertex.

Integrating \eqref{eq: first path integral} over the positions of the charges, the partition function is the Gaussian average of its $N$-th power,
\begin{align}
    Z_N(\Gamma) = \frac{I_N}{Z_G(\Gamma)},\quad I_N= \int \mathcal{D} \phi \, e^{-S[\phi]} \, Q[\phi]^N ,
    \label{eq: new path integral}
\end{align}
where  we denote the charge by
\begin{align}
    Q[\phi] = \frac{1}{2\pi}\int_0^{2\pi} d\vartheta \, e^{i\phi(\vartheta)}.
    \label{eq: screening charge}
\end{align}
\section{Large-$N$ Expansion}
\label{sec: computation}
\subsection{The leading term}
We now turn to the $1/N$ expansion of the integral \eqref{eq: new path integral}.
In this formula only $I_N$ depends on $N$.
At large $N$ the factor $Q^N=e^{N\log Q}$ dominates, and to leading order the kinetic term $S$, which is of order one, can be dropped.
The remaining integral $\int Q[\phi]^N\mathcal{D}\phi$ does not depend on the curve, since $Q$, written in the angle $\vartheta$, is the same functional of $\phi$ for every curve.
The ratio of the integrals on the curve and on the circle is then the ratio of the Gaussian partition functions, with corrections of order $1/N$ computed in Sec.~\ref{sec: subleading}:
\begin{align}
    \frac{Z_N(\Gamma)}{Z_N(\mathbb{S}^1)} = \frac{Z_G(\mathbb{S}^1)}{Z_G(\Gamma)} \left[ 1 + O(1/N)\right].
\end{align}
Since $Z_G\propto(\det\mathcal{N})^{-1/2}$, with the zero mode excluded, this gives an easy expression for $F(\Gamma)$:
\begin{align}
    \boxed{F(\Gamma) 
    = \frac{1}{2} \log \frac{\det \mathcal{N}}{\det \mathcal{N}_\circ}},
    \label{eq: a_zero computed}
\end{align}
where $\mathcal{N}$ and $\mathcal{N}_\circ$ are the Neumann-jump operators of the curve and of the circle whose circumference equals the perimeter of the curve.
We highlight here the ease of obtaining this result with the path integral method; this $F(\Gamma)$ follows immediately from the path integral representation.

For reference, the determinant can also be written through the welding map $\chi(\vartheta)$ of Sec.~\ref{sec: spin} and the curvature $K$ of $\Gamma$, $\oint_\Gamma K\,|dz|=2\pi$, in a form of the Polyakov--Alvarez formula \cite{Polyakov1981,Alvarez1983,OsgoodPhillipsSarnak1988,Kalvin}
\begin{equation*}
12\pi\log\frac{\det\mathcal{N}}{\det\mathcal{N}_\circ}=-\oint_\Gamma K\log\chi'\,|dz|+\frac1{2\pi}\oint\!\!\oint\log|z-z'|\,(d\chi-d\vartheta)\,(d\chi'-d\vartheta') .
\end{equation*}
The double integral is the logarithmic energy of the difference of the harmonic measures of $\Gamma$ seen from inside and from outside, $d\chi/2\pi$ and $d\vartheta/2\pi$.
The welding, and with it each term on the right-hand side, depends on the choice of the interior map, which is defined up to a M\"obius map of the disk; their sum does not.  This formula, in an equivalent form, appears in \cite{Wang2019}.

\subsection{Subleading term}
\label{sec: subleading}
To compute the first correction $a_1(\Gamma)$ we keep the kinetic term.
The critical point of the exponent $-S+N\log Q$ is $\phi=0$; this is a consequence of neutrality, since a background charge would shift it.
We rescale the fluctuations about it, $\phi=X/\sqrt{N}$.
Then $N\log Q$ is of order one and, written in $\vartheta$, the same functional for every curve, while the action $S=\frac{1}{8\pi\beta N}\int_0^{2\pi}d\vartheta\,X\mathcal{N}X$, which carries the shape of the curve, has the factor $1/N$.
To first order in $\mathcal{N}-\mathcal{N}_\circ$,
\begin{align}
    \log\frac{I_N(\Gamma)}{I_N(\mathbb{S}^1)}=-\frac{1}{8\pi\beta N}\int_0^{2\pi}\!\!\int_0^{2\pi}\big(\mathcal{N}-\mathcal{N}_\circ\big)(\vartheta,\vartheta')\,\big\langle X(\vartheta)X(\vartheta')\big\rangle\,d\vartheta\,d\vartheta' ,
    \label{eq: linear response}
\end{align}
where the average is taken with the full weight of $I_N$ on the circle.
\\~\\
\emph{The circle suffices.}
Three facts reduce \eqref{eq: linear response} to a single number of Dyson's circular ensemble.
First, \eqref{eq: linear response} is linear in $\mathcal{N}-\mathcal{N}_\circ$, so the two-point function is needed only on the circle, with the weight of $I_N(\mathbb{S}^1)$.
Second, the relative operator $\mathcal{N}-\mathcal{N}_\circ$, both operators acting on functions of $\vartheta$, is smoothing.  For a smooth curve its matrix elements between the modes $e^{ik\vartheta}$ decay faster than any power of $|k|$.
Modes with $|k|$ of the order of $N$ therefore contribute only corrections smaller than any power of $1/N$, and only the long-wave part of the two-point function, $1\le|k|\ll N$, matters.
Third, at wavelengths much longer than the mean spacing the field is screened and its effective interactions are local, as the first-order computation below shows explicitly.
Every long-wave mode $X_k$ of $X(\vartheta)=\sum_kX_ke^{ik\vartheta}$ then has the same variance $\langle|X_k|^2\rangle=\varkappa$, the inverse stiffness of the fluctuations, so that $\langle X(\vartheta)X(\vartheta')\rangle\simeq\varkappa\,\big(2\pi\delta(\vartheta-\vartheta')-1\big)$, and, since $\mathcal{N}$ annihilates constants,
\begin{align}
    a_1(\Gamma)=-\frac{\varkappa}{4\beta}\,\Tr\left( \mathcal{N} - \mathcal{N}_\circ \right).
    \label{eq: a1 kappa}
\end{align}
The number $\varkappa$ is a property of Dyson's circular ensemble, not of the curve.
\\~\\
\emph{The variance from M\"obius invariance.}
On the circle the two-point function obeys an exact sum rule, a consequence of the M\"obius invariance of the circle (for a review see Ref.~\cite{Forrester2010})
\begin{align}
    \frac1{4\pi^2}\int_0^{2\pi}\!\!\int_0^{2\pi}\cos(\vartheta-\vartheta')\,\big\langle X(\vartheta)X(\vartheta')\big\rangle\,d\vartheta\,d\vartheta'=\frac{(1-\beta)\,\beta N}{1+\beta(N-1)} .
    \label{eq: sum rule}
\end{align}
Since $\langle X(\vartheta)X(\vartheta')\rangle\simeq\varkappa\,\big(2\pi\delta(\vartheta-\vartheta')-1\big)$ at long wavelengths, and $\varkappa$ is needed only at large $N$, this sum rule suffices. Its left-hand side is $\varkappa$, and
\begin{align}
    \varkappa=1-\beta .
    \label{eq: kappa}
\end{align}
The sum rule has an elementary derivation.
A M\"obius map of the unit disk, $g(w)=(w-a)/(1-\bar aw)$ with $|a|<1$, maps the circle onto itself, with $|g(w)-g(w')|=|g'(w)|^{1/2}|g'(w')|^{1/2}|w-w'|$ and $d\vartheta\to|g'|\,d\vartheta$.
The change of variables $e^{i\vartheta_j}\to g(e^{i\vartheta_j})$ in Dyson's integral \eqref{eq: Dyson} therefore gives the identity
\begin{equation*}
    \Big\langle\prod_{j=1}^N|g'(e^{i\vartheta_j})|^{1+\beta(N-1)}\Big\rangle=1 ,\qquad |g'(w)|=\frac{1-|a|^2}{|1-\bar aw|^2} .
\end{equation*}
Its term of second order in $a$ fixes the first Fourier mode of the density of the particles, $\langle|\sum_je^{i\vartheta_j}|^2\rangle=N/(1+\beta(N-1))$.
At fixed positions of the particles the field is Gaussian, and its mean is $i$ times the potential of the charges; averaging over the positions expresses the left-hand side of \eqref{eq: sum rule} through this mode, as $\beta N\big(1-\beta\langle|\sum_je^{i\vartheta_j}|^2\rangle\big)$, which gives \eqref{eq: sum rule}.
\\~\\
\emph{Duality.}
Below we present an alternative derivation of \eqref{eq: kappa}, to show how it follows from the field-theory representation of the Dyson integral.
The computation simplifies if we restrict ourselves to small $\beta$; the exact formula \eqref{eq: kappa} then follows from the duality of Dyson's circular ensemble, $(\beta,N)\to(1/\beta,-\beta N)$ \cite{WitteForrester2015,ForresterJancoviciMcAnally2001}.
Under it the long-wave two-point function of the field transforms, coefficient by coefficient in the $1/N$ expansion, as
\begin{equation*}
    \big\langle X(\vartheta)X(\vartheta')\big\rangle_{1/\beta,\,-\beta N}=-\frac1\beta\,\big\langle X(\vartheta)X(\vartheta')\big\rangle_{\beta,\,N},
\end{equation*}
so that $\varkappa(\beta)=-\beta\,\varkappa(1/\beta)$; the sum rule \eqref{eq: sum rule} obeys it at every $N$.
As a power series in $\beta$, this leaves only a linear function, $\varkappa=\varkappa_0+\varkappa_1\beta$ with $\varkappa_1=-\varkappa_0$.
It therefore suffices to compute $\varkappa$ to first order in $\beta$; all higher orders cancel.
\\~\\
\emph{Computation of $\varkappa$ to first order in $\beta$.}
Writing $\overline{X^k}=\frac{1}{2\pi}\int_0^{2\pi}d\vartheta\,X^k$, the expansion of $N\log Q$ is a series in the cumulants,
\begin{align}
    N\log Q=-\frac12C_2-\frac{i}{6\sqrt{N}}\,C_3+\frac{1}{24N}\,C_4+\dots,\qquad C_2=\overline{X^2},\quad C_3=\overline{X^3},\quad C_4=\overline{X^4}-3\big(\overline{X^2}\big)^2 .
    \label{eq: cumulants}
\end{align}
The quadratic term $-\frac12C_2$ and the kinetic term combine into the operator of Debye--H\"uckel form $\mathcal{M}_\Gamma=1+\mathcal{N}/2\beta N$; the kinetic term must be kept, since $\mathcal{N}$ is of order $N$ at short distances.
We denote by $\langle\dots\rangle_\Gamma$ the average with the Gaussian weight $e^{-\frac{1}{4\pi}\int_0^{2\pi}d\vartheta\,X\mathcal{M}_\Gamma X}$.
On the circle the Gaussian propagator is $\langle X(\vartheta)X(\vartheta')\rangle_\circ=\sum_{k\neq0}e^{ik(\vartheta-\vartheta')}/(1+|k|/\beta N)$, a $\delta$-function smeared over the distance $1/\beta N$, and its long-wave modes have the variance $1$, then $\varkappa_0=1$.
In \eqref{eq: linear response} this is the Gaussian term, $-\frac12\log(\det\mathcal{M}_\Gamma/\det\mathcal{M}_\circ)=-\frac{1}{4\beta N}\Tr(\mathcal{N}-\mathcal{N}_\circ)$.
The first correction comes from the cubic vertex in \eqref{eq: cumulants} taken twice.
Two of the lines that join the two vertices form a loop, the bubble, and the bubble is local, $\langle X_1X_2\rangle_\circ^2\simeq4\pi\beta N\,\delta(\vartheta_1-\vartheta_2)$, since $\sum_k(1+|k|/\beta N)^{-2}\simeq2\beta N$; it gives back the factor $N$ that the two vertices cost.
The bubble adds the mass term $-\frac{\beta}{4\pi}\int_0^{2\pi}d\vartheta\,X^2$ to the exponent
 --  the mass changes from $1$ to $1+\beta$, and $\varkappa=1/(1+\beta)=1-\beta+O(\beta^2)$, that is, $\varkappa_1=-1$.
The quartic cumulant does not contribute at this order, since its self-contractions cancel within the cumulant.
In \eqref{eq: linear response} the correction is the sunset diagram, two cubic vertices joined by three propagators, one of which carries $\mathcal{N}-\mathcal{N}_\circ$,
\begin{align}
    -\frac{1}{48\pi^2 N}\int_0^{2\pi} d \vartheta_1 \int_0^{2 \pi} d \vartheta_2 \left[ \langle X_1 X_2 \rangle_{\Gamma}^3 - \langle X_1 X_2 \rangle_\circ^3\right] = \frac{1}{4N}\, \Tr\left( \mathcal{N} - \mathcal{N}_\circ \right).
    \label{eq: first_trace}
\end{align}
The two orders agree with the duality, $\varkappa_1=-\varkappa_0$.
Hence $\varkappa=1-\beta$, the inverse stiffness of the fluctuations, which reappears as the pressure of the gas in Sec.~\ref{sec: displacement}, and
\begin{align}
    \boxed{a_1(\Gamma) = \frac{\beta - 1}{4 \beta}\, \Tr\left( \mathcal{N} - \mathcal{N}_\circ \right)}.
    \label{eq: a_one computed}
\end{align}
The correction disappears when $\beta=1$, as expected, and the $\beta-1$ factor controls its sign.
\section{The $1/N$ Correction as a Displacement of the Curve}
\label{sec: displacement}
In this section we show that $a_1(\Gamma)$, computed in \eqref{eq: a_one computed}, is proportional to the rate of change of $F(\Gamma)$ under a particular deformation of the curve, so that it shares the conformal covariance of $F(\Gamma)$ discussed in the next section, Sec.~\ref{sec: spin}.

Consider the deformation of the curve across the level lines of the exterior map, $\Gamma_{\varepsilon} = \{z: |w(z)| = 1 + \varepsilon \}$.
In the $z$-plane, $\Gamma_\varepsilon$ has every point on the original curve $z \in \Gamma$ move along its normal by
$\delta n_\varepsilon = {\varepsilon}/{|w'|}$.
All $\Gamma_\varepsilon$ share the angle coordinate $\vartheta$, which we use to define corresponding points for different values of $\varepsilon$.
Let $\mathcal{N}_\varepsilon$ be the Neumann-jump operator of $\Gamma_\varepsilon$.
The rate of change of the logarithm of its determinant is minus the relative trace,
\begin{align}
    \frac{d}{d \varepsilon} \log \det \mathcal{N}_{\varepsilon}\Big|_{\varepsilon=0} = - \Tr\left( \mathcal{N} - \mathcal{N}_\circ \right).
    \label{eq: done in appendix}
\end{align}
Although this relation appears natural, in this form we have not found it in the literature.
It is the case $\delta r=\varepsilon$ of the variational formula \eqref{eq: dlogdet}, derived in Appendix~\ref{app: Neumann_jump_appendix}.
Since $F=\frac12\log(\det\mathcal{N}/\det\mathcal{N}_\circ)$ by \eqref{eq: a_zero computed}, the relation gives $dF(\Gamma_\varepsilon)/d\varepsilon|_{\varepsilon=0}=-\frac12\Tr(\mathcal{N}-\mathcal{N}_\circ)$, which is proportional to $a_1(\Gamma)$ in \eqref{eq: a_one computed}.
With the displacement
\begin{align}\label{dis}
    \varepsilon_N = \frac{1 - \beta}{2 \beta N},
\end{align}
they combine into
\begin{align}
    \frac{a_1(\Gamma)}{N}=\varepsilon_N\,\frac{dF(\Gamma_\varepsilon)}{d\varepsilon}\Big|_{\varepsilon=0},
    \qquad\text{that is,}\qquad
    \log \frac{Z_N(\Gamma)}{Z_N(\mathbb{S}^1)} = F(\Gamma_{\varepsilon_N}) + O(1/N^2).
    \label{eq: displacement}
\end{align}
\begin{figure}[t]
    \centering
    \includegraphics[width=\textwidth]{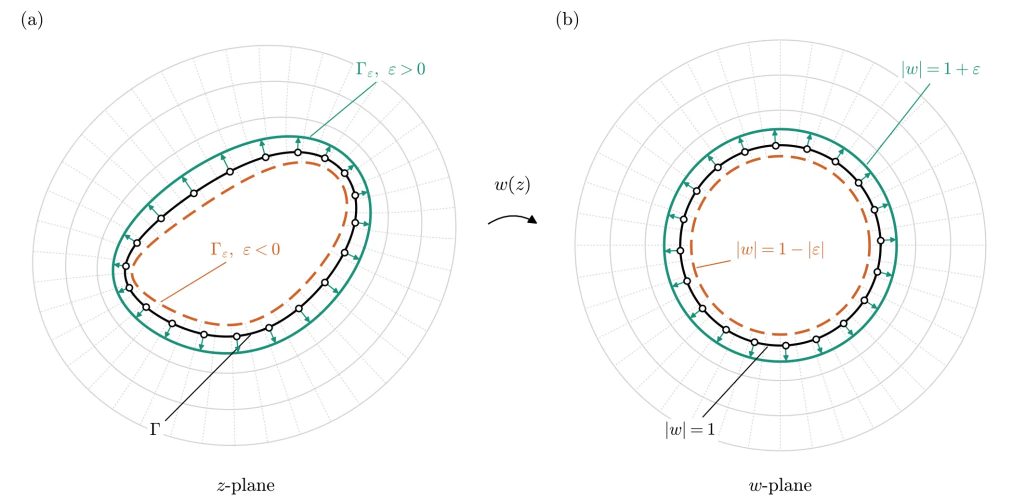}
    \caption{Level lines of the exterior map (schematic; the displacement $\varepsilon$ is exaggerated).
(a) In the $z$-plane, the curve $\Gamma$ (black) carries points equally spaced in the harmonic-measure angle $\vartheta$ (open circles).
The level line $\Gamma_\varepsilon$, $|w| = 1 + \varepsilon$, lies outside $\Gamma$ for $\varepsilon > 0$ (teal) and inside it for $\varepsilon < 0$ (dashed orange), where $w$ is continued across $\Gamma$.
The faint grid shows further level lines (solid) and lines of constant $\vartheta$ (dotted).
Arrows show the displacement of each point along its line of constant $\vartheta$, normal to $\Gamma$, by $\varepsilon/|w'|$; it is largest where the points are farthest apart.
(b) The same in the $w$-plane, where $\Gamma$ is the unit circle, the grid is polar, and every point is displaced by the same amount $\varepsilon$.}
    \label{fig: level lines}
\end{figure} 
The $O(1/N)$ correction thus carries no shape information beyond what is already in the $O(1)$ result. Up to this order, the expansion \eqref{eq: log_expansion} is its leading term on a displaced curve (Fig.~\ref{fig: level lines}).
The gas enters only through the inverse stiffness of the fluctuations, $\varkappa=1-\beta$, in $\varepsilon_N=\varkappa/2\beta N$.
For $\beta<1$, $\varepsilon_N>0$ and the curve moves outward.
For $\beta>1$, $\varepsilon_N<0$ and the curve moves inward.
At the free-fermion point $\beta=1$ the curve does not move, $a_1(\Gamma)=0$, as do all the higher corrections.
The  displacement of the particles, $N\varepsilon_N=(1-\beta)/2\beta$, is the pressure per particle of the gas  \cite{Dyson1962,ForresterJancoviciMcAnally2001}.
The curve is displaced by this pressure, expanding when the pressure is positive and contracting when it is negative.
\section{Conformal Covariance of $F$}
\label{sec: spin}
Unlike the integral at finite $N$, the leading term $F(\Gamma)$ of $\log \,[Z_N(\Gamma)/Z_N(\mathbb{S}^1)]$, computed in \eqref{eq: a_zero computed}, is universal and conformally covariant.
This means two things: (i) $F$ does not depend on $\beta$ or on any other detail of the gas, only on the curve, through its welding; (ii) under deformations of the curve it transforms as the partition function of a two-dimensional conformal field theory.
In this section we make this statement precise.

Besides the exterior map $w$, we now use the interior map $w_{\rm int}: B \to \mathbb{D}$, and we write $\chi = \arg w_{\rm int}$ on $\Gamma$.
Each point of the curve then carries two angles, $\vartheta$, seen from outside, and $\chi$, seen from inside.
The map $\vartheta \mapsto \chi(\vartheta)$ is the conformal welding of $\Gamma$, that is  a smooth one-to-one map of the circle onto itself, with the positive derivative
\begin{align}
  \frac{d\chi}{d\vartheta} = \frac{|w_{\rm int}'|}{|w'|}.
\end{align}
The interior map, and with it $\chi$, is defined up to a M\"obius map of the disk; the quantities below do not depend on this choice. Written in $\vartheta$, the exterior part of $\mathcal N$ is the Dirichlet-to-Neumann operator of the exterior of the unit disk, $|\partial_\vartheta|$, with the kernel $-\frac1\pi\partial_\vartheta\partial_{\vartheta'}\log|e^{i\vartheta}-e^{i\vartheta'}|$.
By the conformal invariance of the Dirichlet energy, the interior part is $|\partial_\chi|$ written in $\vartheta$; its kernel is the same, with $\vartheta$ replaced by $\chi(\vartheta)$.
Subtracting $\mathcal N_\circ=2|\partial_\vartheta|$, we find the kernel of $\mathcal N-\mathcal N_\circ$,
\begin{align}
    \mathcal{N}_{\text{ker.}}(\vartheta, \vartheta') = -\frac{1}{\pi}\,\partial_\vartheta \partial_{\vartheta'} \log\left|\frac{e^{i\chi(\vartheta)} - e^{i\chi(\vartheta')}}{e^{i\vartheta} - e^{i\vartheta'}}\right|,
    \label{eq: relative kernel}
\end{align}
i.e. $-\frac{1}{\pi} \partial_\vartheta \partial_{\vartheta'}$ of the logarithm of the ratio of the distances between two points of $\Gamma$ after being mapped to the circle by $w$ and $w_{\text{int}}$. 
Expanding the logarithm in \eqref{eq: relative kernel} to second order in $\vartheta-\vartheta'$, we find that at the diagonal the kernel is proportional to the Schwarzian of the welding, regarded as the map $e^{i\vartheta}\mapsto e^{i\chi}$ of the unit circle 
\begin{align}
 \mathcal{N}_{\text{ker.}}(\vartheta, \vartheta) =-\frac1{6\pi}\mathcal{S}[\chi].
\end{align}
The  Schwarzian of the welding is
\begin{align}
 \mathcal{S}[\chi] = \{\chi; \vartheta \} + \frac{1}{2} (\chi'^2 -1)
\end{align}
where $\{\chi;\vartheta\}=\chi'''/\chi'-\frac32(\chi''/\chi')^2$; the added term makes $\mathcal{S}[\chi]$ the Schwarzian of the circle map $e^{i\vartheta}\mapsto e^{i\chi}$, written in the angle, and it does not change under a M\"obius map of the disk.

Let each point of $\Gamma$ be displaced along its normal by $\delta n (\vartheta)= \delta r(\vartheta) / |w'|$, where $\delta r$ is the displacement in the plane of $w$.
The linear response of $F$ defines the stress tensor $T(\vartheta)$,
\begin{align}
    \delta F = \frac{1}{\pi}\int_0^{2\pi} d \vartheta \, T(\vartheta) \, \delta r (\vartheta)
    \label{eq: variation}
\end{align}
By the variational formula \eqref{eq: dlogdet} of Appendix~\ref{app: Neumann_jump_appendix} and $F=\frac12\log(\det\mathcal N/\det\mathcal N_\circ)$, $\delta F=-\frac12\oint(\mathcal N-\mathcal N_\circ)(\vartheta,\vartheta)\,\delta r\,d\vartheta$.
Hence the stress tensor is proportional to the diagonal of the kernel of $\mathcal N-\mathcal N_\circ$, making it the Schwarzian of the welding,\footnote{We are grateful to V.~Kalvin for a remark on a draft of the forthcoming paper~\cite{AW}, pointing out that formulas of the same kind, for the first variation of $12\log(\det\mathcal{N}/\det\mathcal{N}_\circ)$ through Schwarzian derivatives, had been obtained earlier, in a different context \cite{TakhtajanTeo2006,SungWang2024}.}
\begin{align}
    T(\vartheta) = \frac{1}{12} \mathcal{S}[\chi](\vartheta).
\end{align}

A deformation of the curve changes its welding.
The new welding can be considered as a composition $\chi(\xi(\vartheta))$ with another smooth map $\xi$ of the circle onto itself, $\xi'>0$, close to the identity when the deformation is small.
Two successive deformations give the composition of two such maps.
The Schwarzian derivative obeys the composition rule $\mathcal{S}[\chi\circ\xi](\vartheta)=\xi'(\vartheta)^2\,\mathcal{S}[\chi](\xi(\vartheta))+\mathcal{S}[\xi](\vartheta)$, so the stress tensor of the deformed curve is
\begin{align}
    \frac{1}{12}\,\mathcal{S}[\chi\circ\xi](\vartheta) = \xi'(\vartheta)^2 \, T\big(\xi(\vartheta)\big) + \frac{1}{12}\,\mathcal{S}[\xi](\vartheta).
    \label{eq: composition}
\end{align}
The first term is the change of $T\,d\vartheta^2$ under the change of variable $\vartheta\to\xi(\vartheta)$; the second term does not depend on the curve.
For a small deformation, $\xi(\vartheta) = \vartheta + \varepsilon v(\vartheta)$, the stress tensor changes by
\begin{align}
    \delta T(\vartheta) = \varepsilon \left[ v T' + 2v' T + \frac{1}{12} (v'''+ v')\right] (\vartheta).
    \label{eq: infinitesimal}
\end{align}
The first two terms above are the transformation of a quadratic differential under the vector field $v$, while the last term is from our central charge $c=1$.
For the Fourier mode $v(\vartheta)=e^{in\vartheta}$ the central term is $-\frac{i}{12}(n^3-n)e^{in\vartheta}$, and it vanishes exactly for $n=0,\pm1$.
These modes generate the M\"obius maps of the circle, the global symmetry already present in the Dyson integrand at finite $N$.
The transformation law in \eqref{eq: infinitesimal} is the infinitesimal co-adjoint action of the Virasoro algebra with central charge $1$ \cite{Witten1988}.
This is the precise statement of conformal covariance for $F(\Gamma)$ -- deformations of the curve act on its response $T(\vartheta)$ through the Virasoro algebra.

Through \eqref{eq: a_zero computed}, the large-$N$ Dyson integral inherits this structure.
In the Coulomb-gas setting the same structure appears through the Grunsky operator \cite{CourteautJohansson2025}.
\section*{Acknowledgments}
A.E. acknowledges support from the University of Chicago through a Quad Summer Undergraduate Research Grant. P.W. thanks I.~Gruzberg, V.~Kalvin, S.~Klevtsov, F.~Viklund, Y.~Wang and A.~Zabrodin for discussions. He thanks Institut Mittag-Leffler, Nordita and KTH (Stockholm) for their hospitality during the work on this subject, and gratefully acknowledges the hospitality of BIMSA and YMSC at Tsinghua University, where the bulk of this work was done.
The results were presented at the IPAM workshop ``New Interactions between Probability and Geometry'' (UCLA, January 26--30, 2026).
\appendix
\section{Variational formula}
\label{app: Neumann_jump_appendix}
Here we find how $\log\det\mathcal N$ changes when the curve is deformed.
We move each point of $\Gamma$ along its line of constant $\vartheta$ (Fig.~\ref{fig: level lines}) by $\delta r(\vartheta)$ in the plane of $w$, that is, by $\delta n=\delta r/|w'|$ along the normal in the plane of $z$.
We show that
\begin{align}
\delta\log\det\mathcal N=-\int_0^{2\pi}(\mathcal N-\mathcal N_\circ)(\vartheta,\vartheta)\,\delta r(\vartheta)\,d\vartheta .
\label{eq: dlogdet}
\end{align}
If the displacement is uniform along the curve, that is, $\delta r=\varepsilon$ is a constant, this formula yields \eqref{eq: done in appendix}; for a general $\delta r$ it gives \eqref{eq: variation}.
As in the text, the operators act on functions with zero mean, and only the ratio $\det\mathcal N/\det\mathcal N_\circ$ is defined.
Since $\mathcal N-\mathcal N_\circ$ is smoothing, that is, its kernel is a smooth function of both variables, the ratio is finite, and its logarithm varies by $\Tr(\mathcal N^{-1}\delta\mathcal N)$.

\emph{Coordinates.}
Outside $\Gamma$ we use the coordinates $r=\log|w|$ and $\vartheta$, the curve frame.
In these coordinates the Laplace equation keeps the form $(\partial_r^2+\partial_\vartheta^2)\Phi=0$, and the Dirichlet energy the form $\int[(\partial_r\Phi)^2+(\partial_\vartheta\Phi)^2]\,dr\,d\vartheta$.
The curve $\Gamma$ is $r=0$, and the moved curve $\Gamma'$ is $r=\delta r(\vartheta)$.
Since the variation is linear in $\delta r$, it suffices to take $\delta r\ge0$; then $\Gamma'$ lies outside $\Gamma$, where $w$ is defined.

\emph{The two sides of the curve.}
We split $\mathcal N=\mathcal N^{\rm int}+\mathcal N^{\rm ext}$ into the Dirichlet-to-Neumann operators of the two sides, $\mathcal N^{\rm int}\phi\,d\vartheta=\partial_n\Phi_{\rm in}\,|dz|$ and $\mathcal N^{\rm ext}\phi\,d\vartheta=-\partial_n\Phi_{\rm out}\,|dz|$, where $\Phi_{\rm in}$ and $\Phi_{\rm out}$ are the harmonic extensions of $\phi$ to the two sides of $\Gamma$ (cf.~\eqref{eq: Neumann}).
On $\Gamma$, $\partial_n=|w'|\,\partial_r$ and $|dz|=d\vartheta/|w'|$, so that $\mathcal N^{\rm int}\phi=\partial_r\Phi_{\rm in}$ and $\mathcal N^{\rm ext}\phi=-\partial_r\Phi_{\rm out}$.
The map $w$ takes the exterior of $\Gamma$ onto the exterior of the unit circle, so that $\mathcal N^{\rm ext}=|\partial_\vartheta|=\frac12\mathcal N_\circ$, and
\begin{align}
\mathcal N^{\rm ext}-\mathcal N^{\rm int}=\mathcal N_\circ-\mathcal N .
\label{eq: D}
\end{align}
By Green's formula, $\oint\phi\,\mathcal N^{\rm int}\phi\,d\vartheta$ and $\oint\phi\,\mathcal N^{\rm ext}\phi\,d\vartheta$ are the Dirichlet energies of $\Phi_{\rm in}$ and $\Phi_{\rm out}$.

\emph{Variation of the energy.}
The operator $\mathcal N+\delta\mathcal N$ of $\Gamma'$ acts on the same functions of $\vartheta$.
We compare the energies of the same $\phi$ on $\Gamma'$ and on $\Gamma$.
Let $\Phi'_{\rm in}$ and $\Phi'_{\rm out}$ be the harmonic extensions of $\phi$ from $\Gamma'$ to its two sides.
To first order, on $\Gamma$ they take the values $\phi-\delta r\,\partial_r\Phi_{\rm in}=\phi-\delta r\,\mathcal N^{\rm int}\phi$ and $\phi-\delta r\,\partial_r\Phi_{\rm out}=\phi+\delta r\,\mathcal N^{\rm ext}\phi$.
The region inside $\Gamma'$ is the region inside $\Gamma$ together with the strip between $\Gamma$ and $\Gamma'$.
Inside $\Gamma$ the new values lower the energy by $2\oint\delta r\,(\mathcal N^{\rm int}\phi)^2\,d\vartheta$, and the strip adds $\oint\delta r\,[(\mathcal N^{\rm int}\phi)^2+(\partial_\vartheta\phi)^2]\,d\vartheta$.
The region outside $\Gamma'$ is the region outside $\Gamma$ less the strip.
Outside $\Gamma$ the new values raise the energy by $2\oint\delta r\,(\mathcal N^{\rm ext}\phi)^2\,d\vartheta$, and the strip removes $\oint\delta r\,[(\mathcal N^{\rm ext}\phi)^2+(\partial_\vartheta\phi)^2]\,d\vartheta$.
The terms with $(\partial_\vartheta\phi)^2$ cancel, and
\begin{align}
\delta\oint\phi\,\mathcal N\phi\,d\vartheta=\oint\delta r\,\big[(\mathcal N^{\rm ext}\phi)^2-(\mathcal N^{\rm int}\phi)^2\big]\,d\vartheta .
\label{eq: dE}
\end{align}
In words, the moving curve transfers the strip from one side to the other, and the energy changes by the difference of the energies of the normal field on the two sides.
For the level lines, $\delta r=\varepsilon$, the exterior operator $|\partial_\vartheta|$ does not change, and the interior part of this computation gives $d\mathcal N^{\rm int}/d\varepsilon=|\partial_\vartheta|^2-(\mathcal N^{\rm int})^2$.

\emph{Hadamard formula for the operator $\mathcal N$.}
As an identity between operators, with $\delta r$ acting by multiplication, \eqref{eq: dE} reads
\begin{align}
\boxed{\delta\mathcal N=\mathcal N^{\rm ext}\,\delta r\,\mathcal N^{\rm ext}-\mathcal N^{\rm int}\,\delta r\,\mathcal N^{\rm int}} .
\label{eq: Hadamard}
\end{align}
It is the analogue, for the Neumann-jump operator, of Hadamard's variational formula for the Green function of a domain (for a textbook, see \cite{Nehari}): the variation is linear in the displacement and quadratic in the normal derivatives on the curve. 
We have not found \eqref{eq: Hadamard} and \eqref{eq: dN} in this form in the literature; the variation \eqref{DNH} of the determinant is known in other forms (Sec.~\ref{sec: spin}).
The quadratic form \eqref{eq: dE} is a particular case of a variational formula of Ref.~\cite{WiegmannZabrodin2022}.
If instead the function on $\Gamma'$ is taken to be the value there of the exterior extension, $\phi-\delta r\,\mathcal N^{\rm ext}\phi$, the formula takes the form $\delta\mathcal N=-\mathcal N\,\delta r\,\mathcal N$.

\emph{Variation of the determinant.}
By \eqref{eq: D} and $\mathcal N=\mathcal N^{\rm ext}+\mathcal N^{\rm int}$, the formula \eqref{eq: Hadamard} can be written in the symmetric form
\begin{align}
\delta\mathcal N=\tfrac12\big[\mathcal N\,\delta r\,(\mathcal N_\circ-\mathcal N)+(\mathcal N_\circ-\mathcal N)\,\delta r\,\mathcal N\big].
\label{eq: dN}
\end{align}
The operators $\mathcal N^{\rm ext}$ and $\mathcal N^{\rm int}$ do not commute, and the symmetric form is what allows the next step.
By the cyclicity of the trace,
\begin{align}\label{DNH}
\delta\log\det\mathcal N=\Tr\big(\mathcal N^{-1}\delta\mathcal N\big)=\Tr\big(\delta r\,(\mathcal N_\circ-\mathcal N)\big).
\end{align}
The operator $\mathcal N-\mathcal N_\circ$ is smoothing, and the trace is the integral of $\delta r$ times its kernel on the diagonal.
This is \eqref{eq: dlogdet}.
With the diagonal $-\frac1{6\pi}\mathcal S[\chi]$ of Sec.~\ref{sec: spin}, it reads $\delta\log\det\mathcal N=\frac1{6\pi}\oint\mathcal S[\chi]\,\delta r\,d\vartheta$; cf.~the variation of the free energy in Ref.~\cite{WiegmannZabrodin2022}.

\emph{The angle on the moved curve.}
We wrote the operator of $\Gamma'$ in the angle $\vartheta$ of $\Gamma$.
For the level lines this is also the angle of $\Gamma'$.
In general the angle of $\Gamma'$ is $\vartheta+v(\vartheta)$, with $v$ of the order of $\delta r$.
Written in $\vartheta$, the operator $\mathcal N_\circ$ of $\Gamma'$ becomes $\mathcal N_\circ+v'\mathcal N_\circ+[v\,\partial_\vartheta,\mathcal N_\circ]$ to first order.
The added operator shifts every Fourier mode $e^{ik\vartheta}$ by the nonzero wavenumbers of $v$, so its product with $\mathcal N_\circ^{-1}$ has zero trace, and the change of the angle does not affect $\det\mathcal N/\det\mathcal N_\circ$ to first order.

\end{document}